\documentclass[twocolumn]{aastex702}

\shorttitle{AGN Stars Mergers}
\shortauthors{Ali-Dib}

\begin{document}

\title{Evolutionary Outcomes of Stellar Mergers in AGN Disks}

\author[0000-0002-6633-376X]{Mohamad Ali-Dib}
\affiliation{Center for Astrophysics and Space Science, NYUAD Research Institute, New York University Abu Dhabi, PO Box 129188, Abu Dhabi, UAE}
\email[show]{malidib@nyu.edu}
\correspondingauthor{Mohamad Ali-Dib}

\begin{abstract}
{ Stars embedded in active galactic nucleus (AGN) disks can accrete to very high masses, until wind loss balances accretion. Here we study mergers between such AGN stars using MESA simulations.
Our parent models are taken from a single AGN star-growth sequence, at constant disk density, spanning $1.00$--$871\,M_\odot$. We assume head-on collisions without rotation, then build mass-conserving remnants by entropy sorting, and heat each with $f_{\rm heat}=0.3$, 0.6, or 0.8 of the available contact energy.
We find that most remnants shed their merger history: collision heat is radiated away, and disk accretion and wind loss drive each star to a hydrogen-rich equilibrium of $\sim 930\,M_\odot$ within 4-42 Myr. The exceptions reflect a competition between collision heating, nuclear burning, and pressure support. Strong heating can drive radial motion that damps before the disk restores the same equilibrium, a depleted core can undergo pair-softened global collapse, and entropy sorting can bury low-entropy gas until it burns faster than the star can adjust. The $871.4+871\,M_\odot$ merger uniquely lacks the heat to support its full mass at every heat fraction, so a zero-ejecta prescription cannot yield a hydrostatic remnant.
We conclude that most evolvable remnants follow different
post-merger paths but converge to the mass selected by disk accretion and
stellar wind loss.}
  \end{abstract}


\section{Introduction}\label{sec:intro}

Dense gas disks surround accreting supermassive black holes, and their outer
regions can become self-gravitating, form stars, and supply gas to them
\citep{SirkoGoodman2003,GoodmanTan2004,ThompsonQuataertMurray2005}.  The disk
can also capture stars from a nuclear cluster
\citep{ArtymowiczEtAl1993,FabjEtAl2020}, and accretion can then increase the
mass of a low-mass star \citep{DaviesLin2020}.

The gas enters from outside the stellar photosphere, and this supply changes
the interior evolution; it can maintain a large convective core and add new
hydrogen.  At high mass, a strong wind can balance accretion, and this balance
can make a long-lived ``immortal'' or ``forever'' AGN star
\citep{CantielloJermynLin2021,JermynEtAl2021,
DittmannCantielloJermyn2021}.

This state is not universal: weak internal mixing lets the core use its
hydrogen and leave the main sequence \citep{AliDibLin2023,Xu2025}, while the
disk composition and supply time also change the result
\citep{DittmannJermynCantiello2023,DittmannCantiello2025,FabjEtAl2025}.
Radiative feedback and disk geometry can reduce the gas supply
\citep{ChenEtAl2024,ChenJiangGoodman2025,XuChenLin2026,
DittmannCantiello2026,goodman2026}, so each disk model gives its own equilibrium mass.

AGN stars can change the disk and make observable products: their winds add
material to the disk, and their deaths can make compact remnants and
transients \citep{HuangLinShields2023,FryerEtAl2025}.  Thermal regulation also
changes their number and merger rate \citep{ChenLin2024}.

Migration, gravitational focusing, and gas-driven secular dynamics can cause stellar collisions in the
disk. An AGN-grown parent is not an ordinary zero-age star.  Its core can
be large and almost homogeneous, radiation pressure can dominate its
interior, and the disk continues to supply external gas.  A merger of two such
stars can make a very massive remnant \citep{JermynEtAl2022}.

This work constitutes a first one-dimensional MESA survey where we use entropy
sorting to make a hydrostatic merger model
\citep{LombardiEtAl2002,GaburovEtAl2008}, in which lower-entropy material moves
below higher-entropy material.  Similar models can start one-dimensional
stellar evolution calculations
\citep{GlebbeekEtAl2013,SchneiderEtAl2020,HellerEtAl2025}.

We grow one MESA star at constant disk density from $1\,M_\odot$ to an AGN-fed state at
$871.4\,M_\odot$, save parent models from this sequence, merge all parent
pairs combinations, and then evolve each remnant in the same disk.
The models use head-on, low-angular-momentum impacts and do not
include prompt ejecta.  We identify the long-term branch and the boundaries
that need multidimensional calculations.

\section{Models and Merger Construction}\label{sec:methods}

\subsection{Introductory discussion}
{The growth of stars embedded in AGN disks depends on the availability of
gas in their vicinity and the efficiency with which it is replenished.
Even in the absence of stellar migration, Keplerian shear brings gas from
neighboring orbits into the stellar feeding zone, whose width increases
as the Hill radius, $R_{\rm H}=R(M_\star/3M_{\rm BH})^{1/3}$, grows with
stellar mass \citep{GoodmanTan2004}. In a marginally self-gravitating AGN
disk ($Q\simeq1$), the midplane density scales as
$\rho\propto M_{\rm BH}R^{-3}$ \citep{CantielloJermynLin2021}. For a
$10^8\,M_\odot$ SMBH, our adopted density of
$6.3\times10^{-18}\,\mathrm{g\,cm^{-3}}$ corresponds to an orbital radius
of $\sim5.1$ pc.

At this distance, we expect the stars to reside in the dusty AGN torus,
the gas reservoir feeding the inner, geometrically thin accretion disk.
This radius ($R\simeq10^6\,r_{\rm g}$, where
$r_{\rm g}=GM_{\rm BH}/c^2$) falls within the region where gas accretion
can produce massive stars in both disk models considered by
\citet[their Figure~3]{FabjEtAl2025} for a $10^8\,M_\odot$ SMBH.
Such massive stars could themselves act as gravitational centers around
which individual dusty clouds assemble, potentially contributing to the
clumpy structure of AGN tori \citep[e.g.,][]{NenkovaEtAl2008}.

Approximating the local gas distribution by a smooth Keplerian disk,
the gas mass contained within one Hill radius of the orbit of a
$10\,M_\odot$ star is
$2\pi^2RR_{\rm H}^2\rho\simeq2500\,M_\odot$, although only a fraction
of this material may ultimately be accreted. Furthermore, even for a
$10^3\,M_\odot$ star, the Hill radius ($\sim0.076$ pc) remains
substantially smaller than the disk scale height ($\sim0.25$ pc),
making deep gap formation unlikely under this approximation
\citep{crida}. Indeed, recent calculations incorporating both gap
opening and radiative feedback yield equilibrium stellar masses
approaching $10^3\,M_\odot$ \citep{DittmannCantiello2026}. The maximum
attainable stellar mass nevertheless remains sensitive to the local gas
distribution, the degree of clumpiness of the torus, and the efficiency
of gas accretion. }

\subsection{Parent sequence and disk model}

We use MESA revision r15140 and the \texttt{approx21.net} reaction network
\citep{PaxtonEtAl2011,PaxtonEtAl2013,PaxtonEtAl2015,PaxtonEtAl2018,
PaxtonEtAl2019,JermynEtAl2023}, following the AGN-star method of
\citet{CantielloJermynLin2021} and \citet{AliDibLin2023}.

The first model is a $1\,M_\odot$ zero-age main-sequence star, and the accreted
gas has hydrogen and helium mass fractions of 0.72 and 0.28.  The disk has a
density of $6.3\times10^{-18}\,\mathrm{g\,cm^{-3}}$ and a sound speed of
$10\,\mathrm{km\,s^{-1}}$, while we keep the accretion, wind, opacity, and
mixing rules constant.

We save models at 1, 3, 10, 30, 100, 300, and
$871.4\,M_\odot$, all from one continuous track.  The first six models are
growth checkpoints, whereas only the $871.4\,M_\odot$ pair is near the AGN
equilibrium. 

However, as discussed in \cite{AliDibLin2023}, and can be seen in \cite{CantielloJermynLin2021}, from an interior structure point of view, this approach is  equivalent to generating steady-state stars whose equilibrium masses correspond to these values through varying the disk conditions. Thus our model should be seen as collisions between stars at equilibrium rather than transient phases.

\subsection{Merger construction}
We treat each collision as a head-on impact between two nonrotating stars.  We
  set the impact parameter and the initial stellar spins to zero.  The
  prescription retains the full mass of both parent stars, so it does not include
  mass loss or collision ejecta.  It also does not calculate the hydrodynamic
  impact itself.  Instead, it combines the Lagrangian shells from both stars and
  sorts them by specific entropy.  Low-entropy material moves toward the center,
  whereas high-entropy material forms the outer layers.  Each shell keeps its
  original isotope abundances during this sorting step.  A conservative
  finite-volume map then transfers the sorted entropy and composition profiles
  onto the new mass grid.  This map conserves the mass of each isotope and
  reduces numerical errors across sharp composition boundaries.  We use the
  larger parent as the initial structural template and rescale its mass coordinate
  to the combined stellar mass.  \texttt{MESA} then relaxes this template toward
  the mapped entropy and composition profiles while it restores hydrostatic
  equilibrium.  The resulting model represents a mass-conserving,
  entropy-sorted post-merger remnant rather than a resolved simulation of the
  collision.

This model does not calculate ejecta, rotation, shock geometry, or
multidimensional mixing \citep{LombardiEtAl2002,GaburovEtAl2008}.

The parent masses are $M_1$ and $M_2$, and their contact radii are $R_1$ and
$R_2$.  We calculate the available contact energy and deposited heat as
\begin{equation}
 E_{\rm contact}=\frac{G M_1M_2}{R_1+R_2},\qquad
 E_{\rm heat}=f_{\rm heat}E_{\rm contact}.
\end{equation}
Here, $G$ is the gravitational constant, and the retained heat fraction
$f_{\rm heat}$ is 0.3, 0.6, or 0.8.  This fraction is a free parameter; no
published model gives one value for all AGN-star collisions.  The model
assigns the other energy to unresolved motion, rotation, radiation, or
ejecta; a radiation-dominated homologous profile sets the heat distribution,
and the finite contact energy limits its amplitude.

\subsection{Dynamical and secular continuations}
After we construct the post-merger remnants and follow their initial thermal response, we examine the later evolution of the remnants that develop dynamically significant radial motion.

 We continue the five remnants whose radial flow reaches Mach 0.1.  At this
  conservative threshold, the flow speed is 10\% of the local sound speed and the hydrostatic treatment starts to become unreliable.  We therefore switch to MESA's cell-centered approximate Riemann solver before the motion becomes fully dynamical \citep{PaxtonEtAl2018}.  We retain the saved radial velocity and use \texttt{approx21\_plus\_co56.net}, adaptive mesh refinement, and a momentum surface boundary.  We turn off disk accretion, winds, and mixing during these short dynamical runs.

 We define a settled remnant as a gravitationally bound post-merger star whose
  large-scale radial motion has decayed enough for quasi-static evolution to
  resume.  A remnant must pass four numerical tests to receive this
  classification: the run must cover at least 50 onset dynamical times; the inner
  99\% of its mass must have a Mach number below 0.03; its total energy
  $E_{\rm tot}$ must be negative; and no outward-moving shell can be both
  unbound and faster than the local escape speed.  The code can remove a
  detached surface layer only when its mass fraction is below $10^{-8}$.

For these cases we define the collapse boundary by the following condition.  A late radial
  model must reach $\log_{10}(T_{\rm c}/\mathrm{K})=9.75$, have at least 90\% of
  its mass moving inward, reach a maximum infall speed above
  $8\times10^8\,\mathrm{cm\,s^{-1}}$, and produce no ballistic ejecta.  The
  temperature limit stops the small nuclear network before compact-object
  formation.
  
For models that become settled remnants, we turn off 
radial-velocity variables and restore the AGN boundary during $10^4$ yr.

\begin{table*}[t]
\centering
\caption{Symbols used in the model and state tests.\label{tab:symbols}}
\footnotesize
\renewcommand{\arraystretch}{1.00}
\begin{tabular}{@{}p{0.12\textwidth}p{0.32\textwidth}
                    p{0.14\textwidth}p{0.32\textwidth}@{}}
\hline\hline
Symbol & Definition & Symbol & Definition \\
\hline
$M_1,M_2$ & Parent masses
  & $R_1,R_2$ & Parent radii at contact \\
$M,m,q$ & Total mass, enclosed mass, and $q=m/M$
  & $M_\odot$ & Solar mass \\
$E_{\rm contact}$ & Available contact energy
  & $E_{\rm heat}$ & Heat in the hydrostatic surrogate \\
$E_{\rm tot}$ & Gravitational, internal, and kinetic energy
  & $X_{56},T_{\rm c}$ & Central $^{56}$Ni fraction and temperature \\
$f_{\rm heat}$ & Retained heat fraction
  & $X_{\rm H},X_{\rm c}$ & Local and central hydrogen fractions \\
$u$ & Specific internal energy
  & $\epsilon_{\rm nuc}$ & Specific nuclear-energy rate \\
$t_{\rm heat}$ & Nuclear-heating time, $u/\epsilon_{\rm nuc}$
  & $t_{\rm dyn}$ & Dynamical time, $(G\rho)^{-1/2}$ \\
$\rho,T$ & Local density and temperature
  & $v_r,c_s$ & Radial velocity and sound speed \\
$\Gamma_1$ & First adiabatic exponent
  & $\langle\Gamma_1-4/3\rangle_P$ & Pressure-weighted stability margin \\
$G$ & Gravitational constant
  & $n$ & Polytropic index \\
\hline
\end{tabular}
\end{table*}

\section{Results}\label{sec:results}

\subsection{Relevant interior states}\label{sec:interior-comparison}
The following definitions describe the interior states and calculation boundaries that the merger remnants in our model actually reach as they relax and evolve in the AGN disk.

\textit{Thermally relaxed secular checkpoint (T).}---The star has restored
hydrostatic and thermal balance, and its convective interior is hydrogen rich.
Nuclear heating is much slower than dynamical adjustment, while the disk still
changes the total mass on a secular time and small entropy and composition
differences can remain.  Thus, (T) is an intermediate state, not the final AGN
equilibrium.

\begin{figure*}[t]
\centering
\includegraphics[width=\textwidth]{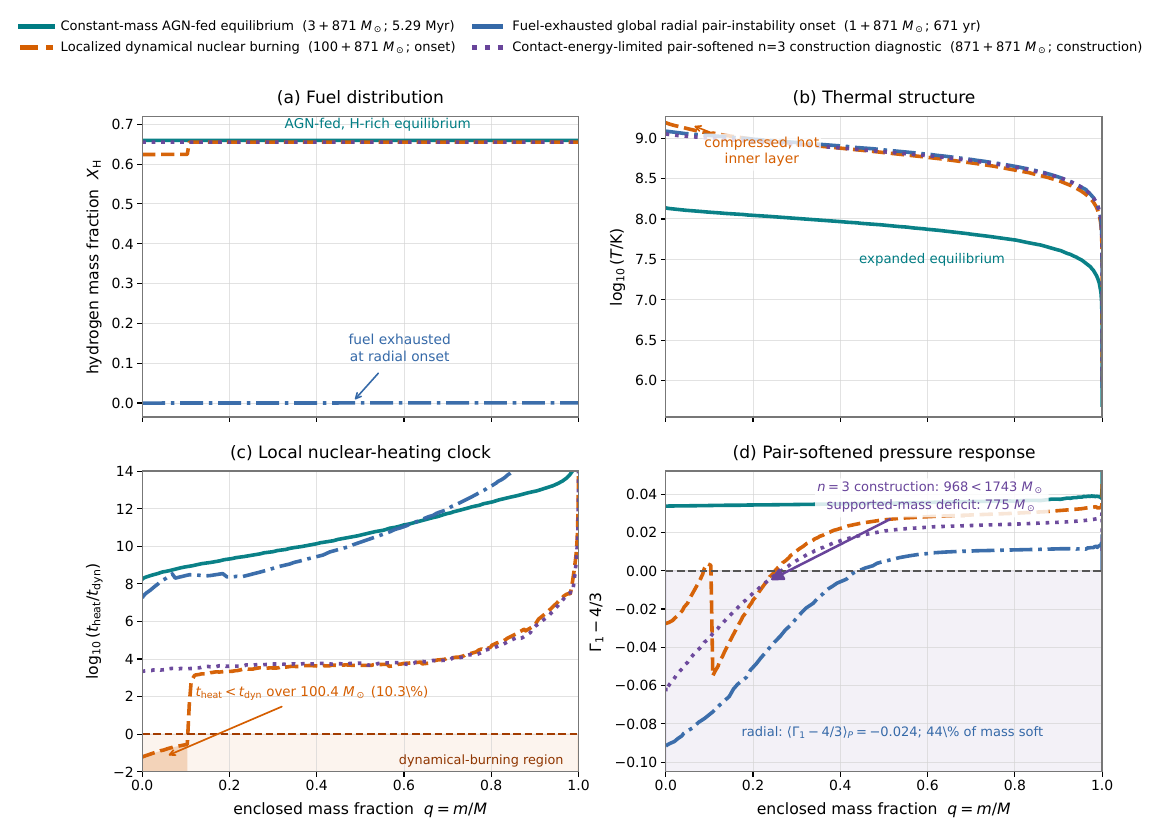}
\caption{Regime-defining interior states at $f_{\rm heat}=0.3$.  Curves show E for the
$3.001+871.4\,M_\odot$ model, N for $100.4+871.4\,M_\odot$, Rf for
$1.00+871.4\,M_\odot$, and S for $871.4+871.4\,M_\odot$, while the panels give
hydrogen fraction, temperature, $t_{\rm heat}/t_{\rm dyn}$, and
$\Gamma_1-4/3$.  Orange marks fast burning, and gray marks pair softening.
Here, $q=m/M$, and the profiles are not coeval.\label{fig:interiors}}
\end{figure*}

\textit{Local-burning boundary (N).}---The star remains globally hydrostatic
and radially quiet, although entropy sorting and compression make a hot inner
region that can be hydrogen poor.  We require
$t_{\rm heat}\leq t_{\rm dyn}$ in at least three zones, and these zones must
contain at least $10^{-4}$ of the mass.  We repeat the calculation with nuclear energy generation turned off.  This
  no-burning control must remain below radial Mach 0.1, which confirms that the
  identified instability comes from rapid nuclear burning rather than from the
  merger construction or residual radial motion.  The example in
Figure~\ref{fig:interiors} has fast burning in the inner 10.3\% of its mass. Note that (N) does not necessarily predict an explosion or a pulse.

\textit{Prompt radial onset (Rh).}---Collision heat makes a coherent velocity
field in a hydrogen-rich star, while the pressure-weighted stability margin
remains positive and nuclear heating remains slow.  We record onset at radial
Mach 0.1, where inertial stress is about 1\% of pressure stress; this value is
an operational marker, not a physical bifurcation or a MESA limit
\citep{MihalasMihalas1984,PaxtonEtAl2015}.

\textit{Late radial onset (Rf).}---The star first uses its central hydrogen and
helium, and its hot interior then becomes broadly pair softened.  In the
example, 43.6\% of the mass has $\Gamma_1<4/3$; slow nuclear heating cannot
restore support, so the whole star starts coherent contraction.  Thus, (Rf) and
(Rh) have different interior causes.

\textit{Support boundary (S).}---This construction is hydrogen rich and
radiation dominated, and it burns slowly.  Local pair creation lowers
$\Gamma_1$ to about 1.27, while the $n=3$ estimate supports only
$968\,M_\odot$ of the retained $1743\,M_\odot$.  The finite heat budget cannot
make the requested full-mass surrogate.  (S) occurs before an evolved velocity
sequence.

\textit{Settled bound remnant.}---This state follows (Rh) in two cases after the
coherent velocity field has damped.  The star remains hydrogen rich, bound,
and free of resolved ejecta, while its interior is quiet but not yet in disk
balance.  The restored disk drives a late secular evolution.

\textit{AGN equilibrium (E).}---This endpoint is hydrostatic, expanded, and
hydrogen rich, with a nearly homogeneous convective region in which
$X_{\rm H}\simeq0.65$.  It has $\Gamma_1>4/3$ and slow nuclear heating;
accretion balances the wind, while mass and central hydrogen show no
systematic drift during the test window. 

\textit{Collapse boundary (C).}---This endpoint follows (Rf): the core has used
its fuel, pair creation softens a broad part of the interior, and every mass
shell moves inward.  Temperature and infall speed increase quickly, while
photodisintegration changes heavy nuclei back into lighter nuclei.  (C) is a
network boundary, not a black hole or a calculated compact remnant.

The (N?) and (S?) symbols mark unknown final states and show the last computed
interior, not a terminal result.   An (S+N) model meets both criteria: the available collision heat cannot support
  the full remnant in hydrostatic equilibrium, and one part of its interior also
  burns faster than it can adjust dynamically.  The first condition concerns the
  support of the whole star, whereas the second concerns rapid nuclear burning
  in a local region.

Figure~\ref{fig:interiors} compares four representative structures whose
profiles have different ages.

\subsection{State map and quasi-static tracks}\label{sec:equilibrium}

\begin{figure*}[t]
\centering
\includegraphics[width=\textwidth]{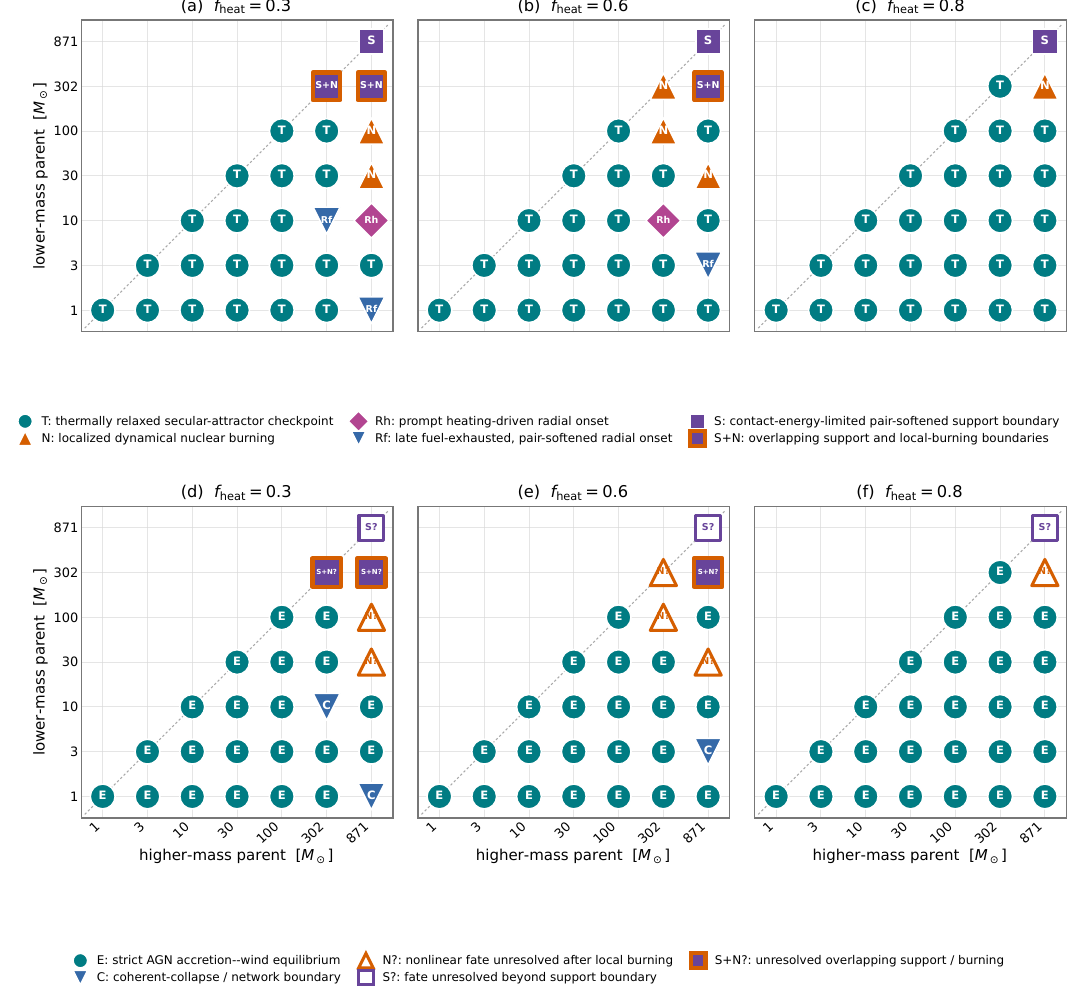}
\caption{Computed MESA grid: intermediate stages above, final/furthest-resolved stages below.
Columns give
$f_{\rm heat}=0.3$, 0.6, and 0.8, with the top row showing T, N, Rh, Rf, S, and
S+N and the bottom row showing E, C, N?, S?, and S+N?.  Each symbol is one MESA
model, the diagonal marks equal parents, and we do not interpolate boundaries.
\label{fig:outcomes}}
\end{figure*}

Figure~\ref{fig:outcomes} separates the first post-merger state from the
furthest ``final'' state.  For heat fractions of 0.3, 0.6, and 0.8, the intermediate stages row
shows 20, 21, and 26 thermally relaxed cases; 2, 3, and 1 local
dynamical-burning cases; 3, 2, and 0 radial-onset cases; and 3, 2, and 1
support-boundary cases.  Radial onset includes both prompt and late onset, and
orange borders mark support-boundary cases that also undergo local dynamical
burning.

The final stages row shows 21, 22, and 26 AGN equilibria; 2, 1, and 0
coherent-collapse boundaries; 2, 3, and 1 unresolved local-burning cases; and
3, 2, and 1 unresolved support-boundary cases.  All 67 thermally relaxed
tracks reach AGN equilibrium; two prompt radial-onset tracks settle and then
reach the same state, which raises the total to 69, while three late
radial-onset tracks reach coherent collapse.  Six local-burning cases and six
support-boundary cases remain unresolved, with three cases belonging to both
groups.

The 67 direct quasi-static tracks evolve for $4.18$--$42.15$ Myr, with final
masses of $920.20$--$950.88\,M_\odot$ and central hydrogen fractions of
0.65--0.66.

The disk, not the sum of the parent masses, sets the final mass.  The final
interior is hydrostatic and fuel replenished, and its convective region is
almost homogeneous; accretion and wind maintain this structure.

\begin{figure*}[t]
\centering
\includegraphics[width=\textwidth]{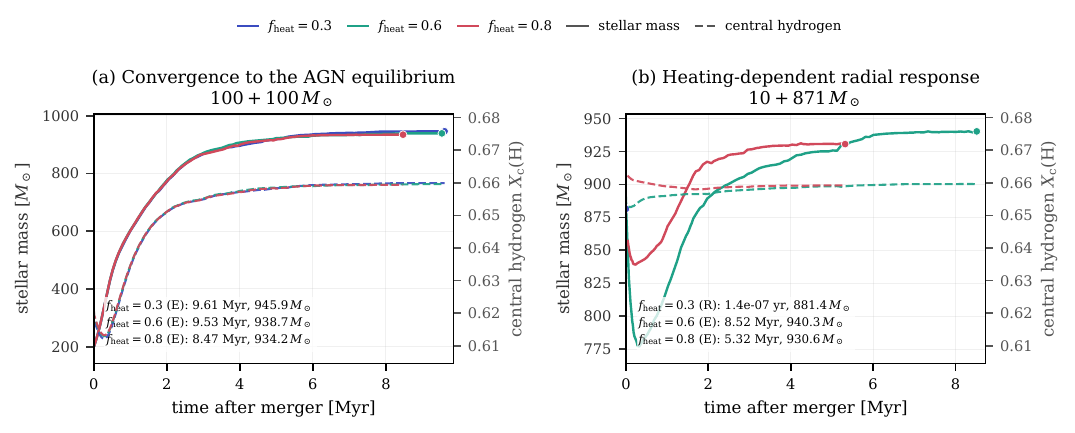}
\caption{Mass and central hydrogen during stellar evolution.  Solid curves show
mass, and dashed curves show central hydrogen.  Panel (a) reaches E at all
heat fractions, while panel (b) reaches Rh at $f_{\rm heat}=0.3$ and E at 0.6
and 0.8.  The Rh point marks onset, and Figures~\ref{fig:radial-terminal} and
\ref{fig:settled-secular} show its later evolution.
\label{fig:histories}}
\end{figure*}

Figure~\ref{fig:histories} shows this loss of merger memory.  Although the
$100.4+100.4\,M_\odot$ tracks start with different heat inputs, all three reach
the same mass and central hydrogen.  The $10.06+871.4\,M_\odot$ model follows
different routes: it reaches (Rh) at $f_{\rm heat}=0.3$ and (E) directly at 0.6
and 0.8, while the (Rh) case later settles and returns to (E) through the
approximate thermal projection.

\subsection{Local burning and radial motion}\label{sec:dynamical}

The six primary (N) cases have
$\min(t_{\rm heat}/t_{\rm dyn})=0.060$--0.894, and their fast-burning regions
contain 1.12\%--65.6\% of the mass, while each no-burning control test remains below
radial Mach 0.007.  The $30.01+871.4\,M_\odot$ pair gives the clearest repeat,
reaching (N) at $f_{\rm heat}=0.3$ and 0.6 with minimum ratios of 0.287 and
0.278.  These runs do not show if burning spreads, pulses, or ejects mass.

Two radial cases reach (Rh) after 4.49--36.5 s.  Their interiors remain
hydrogen rich, and their positive pressure-weighted stability margins,
$\langle\Gamma_1-4/3\rangle_P=0.0357$--0.0576, show that they remain globally
stable against pair-softening collapse.
Nuclear heating remains dynamically slow, so their onset comes from the
imposed collision heat.

Three radial cases reach Rf after 671--684 yr, by which time their cores have
used hydrogen and helium.  Pair softening affects 43.6\%--45.6\% of their mass,
their mean stability margin is about $-0.024$, and slow nuclear heating cannot
stop the global contraction
\citep{BarkatEtAl1967,BondArnettCarr1984,Woosley2017}.

The Riemann runs resolve the next stage, and both (Rh) cases become settled bound
remnants.  The $f_{\rm heat}=0.3$, $10.06+871.4\,M_\odot$ model settles after
53.86 onset dynamical times with an inner-99\% Mach number of
$7.15\times10^{-4}$, and the run removes a detached numerical skin of
$1.55\times10^{-9}\,M_\odot$.  The $f_{\rm heat}=0.6$,
$10.06+302.1\,M_\odot$ model remains fully retained and reaches 432.2 onset
dynamical times and Mach $1.60\times10^{-4}$.  Both remnants have negative
total energy and no ballistic ejecta.

The three (Rf) cases reach (C) after 133.3, 211.0, and 216.6 s, with every shell
moving inward, maximum infall speeds of
$1.14$--$1.47\times10^9\,\mathrm{cm\,s^{-1}}$, and no outward unbound shell.
The central $^{56}$Ni fraction first reaches 0.149--0.213 and then falls to
$4.32\times10^{-4}$--$1.83\times10^{-3}$, while central helium rises to
0.427--0.535.  These changes show photodisintegration into light nuclei, and
the largest relative energy error is $8.75\times10^{-3}$.

\begin{figure*}[t]
\centering
\includegraphics[width=\textwidth]{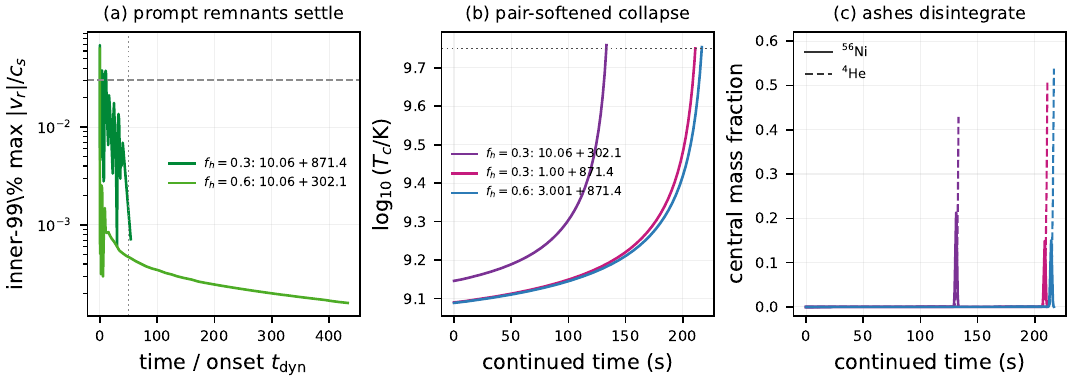}
\caption{Hydrodynamic evolution after radial Mach 0.1.  Panel (a) shows both
Rh cases settling, panel (b) shows three Rf cases reaching C, and panel (c)
shows that photodisintegration decreases $^{56}$Ni and increases $^4$He.  Rh
ends as a settled remnant, whereas Rf ends at the network boundary, not a
compact object.\label{fig:radial-terminal}}
\end{figure*}

We restore the disk around both settled remnants.  The direct
$312.15\,M_\odot$ model grows to $926.09\,M_\odot$ in 10.01 Myr, with a final
central hydrogen fraction of 0.65.

The projected $881.42\,M_\odot$ model first decreases to
$877.01\,M_\odot$ and then grows to $931.83\,M_\odot$ in 11.17 Myr, with a
final central hydrogen fraction of 0.65

\begin{figure*}[t]
\centering
\includegraphics[width=\textwidth]{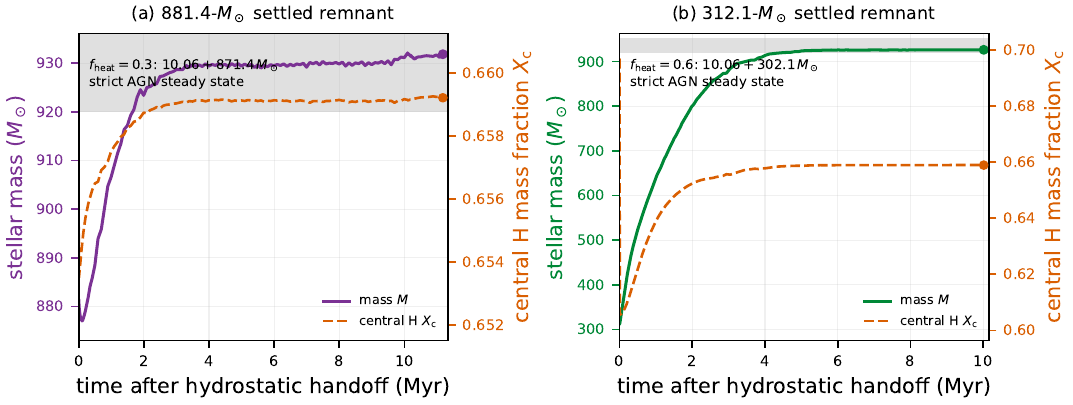}
\caption{Disk evolution of the settled remnants.  Solid curves show mass, and
dashed curves show central hydrogen, while the gray band gives the 67 direct
equilibria.  Panel (a) uses the thermal projection, and panel (b) uses the
direct handoff.
\label{fig:settled-secular}}
\end{figure*}

\subsection{Merger of the two high-mass parents}\label{sec:support}

The $871.4+871.4\,M_\odot$ case is the merger between the two highest mass parents. These masses are physically significant (and in a different regime than say 300-300 $M_\odot$ mergers) since, as can be seen in \cite{CantielloJermynLin2021}, they are around the maximal asymptotic values reached by ``forever'' stars no matter the disk density.

Our construction assumes that the
  collision ejects no material, so the trial remnant retains the combined mass
  of $1742.7\,M_\odot$.  We then use an $n=3$ polytropic approximation, which is
  appropriate for a radiation-pressure-dominated star, to estimate how much
  mass the entropy supplied by the finite collision-heating budget can support
  in hydrostatic equilibrium.  For $f_{\rm heat}=0.3$, 0.6, and 0.8, the
  supported mass falls short of the retained mass by 775, 673, and
  $602\,M_\odot$, respectively.  The one-dimensional pipeline therefore cannot
  construct a hydrostatic remnant that retains the full parent mass, and we
  classify all three cases as support-boundary cases.  This result does not definitively show
  that a physical merger cannot form a bound remnant, because real collisions
  can eject mass or gain additional support from rotation and internal motion.

  The failed construction is not simply a more massive AGN equilibrium.  Pair
  creation lowers the local $\Gamma_1$ to about 1.27, while
  $t_{\rm heat}/t_{\rm dyn}>1900$ shows that nuclear burning is too slow to
  restore support dynamically.  Because the pipeline produces no accepted
  full-mass hydrostatic model, we cannot start a velocity evolution for these
  cases.

  Three additional support-boundary cases also meet the local-burning
  criterion.  We label them (S+N) because they have both a global support deficit
  and a localized fast-burning region, but their nonlinear final outcomes remain
  unresolved.

\section{Discussions and Conclusions}\label{sec:discussion}

{ 
We investigated how stellar mergers alter the evolution of AGN-fed stars.
The main result is that 69 of the 84 merger models converge to a
hydrogen-rich accretion--wind equilibrium near $930\,M_\odot$. Expansion
and radiative diffusion remove the merger-induced entropy perturbation
on a thermal timescale, while convection mixes the accreted hydrogen
and mass turnover dilutes the original composition gradients. The
remnants therefore lose most memory of their parent masses and
deposited collision heat. Their final interiors are hydrostatic,
strongly convective, nearly homogeneous, and continuously replenished
with fresh hydrogen. The equilibrium mass is set by the adopted disk
density, sound speed, and prescriptions for accretion and mass loss.

The departures from quasi-static evolution arise from four distinct
physical processes, some of which can operate simultaneously.

\begin{itemize}

\item \textit{Rapid local nuclear burning.}
Entropy sorting can bury low-entropy material and compress it until
nuclear heating becomes faster than dynamical adjustment, even though
the rest of the star remains hydrostatic. This occurs in the
$100.4+871.4\,M_\odot$ case at $f_{\rm heat}=0.3$, the
$30.01+871.4\,M_\odot$ case at 0.3 and 0.6, and the
$100.4+302.1\,M_\odot$ case at 0.6. Whether this localized burning
subsequently spreads, drives pulsations, or ejects mass remains
uncertain.

\item \textit{Insufficient hydrostatic support.}
At higher retained masses, the available collision energy can be
insufficient to support the entire remnant against gravity. This
condition can coexist with rapid local nuclear burning. The
$302.1+302.1\,M_\odot$ remnant exhibits both phenomena at
$f_{\rm heat}=0.3$, with only rapid local burning persisting at 0.6.
Similarly, the $302.1+871.4\,M_\odot$ remnant exhibits both phenomena
at 0.3 and 0.6, with only rapid local burning persisting at 0.8.
Additional heat therefore removes the global support deficit before
it removes the local fast-burning region.

The most extreme example is the $871.4+871.4\,M_\odot$ merger, for
which none of the three heat fractions yields a hydrostatic
$1743\,M_\odot$ remnant under the zero-ejecta assumption. Determining
the bound mass and internal structure of such a remnant requires
multidimensional radiation-hydrodynamic calculations.

\item \textit{Prompt radial motion.}
Collision heating drives coherent radial motion in the
$10.06+871.4\,M_\odot$ case at $f_{\rm heat}=0.3$ and the
$10.06+302.1\,M_\odot$ case at 0.6. Both remnants remain hydrogen
rich and globally stable against pair-induced collapse. Their radial
motion subsequently damps, allowing them to resume quasi-static
evolution and eventually reach accretion--wind equilibrium.

The $312.15\,M_\odot$ remnant reaches $926.09\,M_\odot$ after
10.015 Myr, while the thermally projected $881.42\,M_\odot$
remnant reaches $931.83\,M_\odot$ after 11.179 Myr. Although their
initial post-merger masses differ by a factor of 2.8, their
equilibrium masses differ by only 0.6\%. This convergence suggests
that the equilibrium mass is largely insensitive to the preceding
dynamical evolution. The evidence is strongest for the first
remnant, whose evolution was followed directly without an
intermediate thermal projection.

\item \textit{Pair-induced collapse.}
The $1.00+871.4\,M_\odot$ and $10.06+302.1\,M_\odot$ remnants at
$f_{\rm heat}=0.3$, and the $3.001+871.4\,M_\odot$ remnant at 0.6,
undergo a delayed dynamical instability following the depletion of
central hydrogen and helium. Electron--positron pair creation
softens the equation of state over a substantial fraction of the
stellar interior, reducing pressure support and driving coherent
contraction that develops into global collapse.

\end{itemize}

The sensitivity of these evolutionary outcomes to the retained
collision heat is largely confined to models near a physical
threshold. Of the 28 parent pairs, 19 exhibit the same initial
behavior at all three heat fractions. In the remaining nine pairs,
the deposited energy is comparable to that required to expand and
support the remnant. Increasing $f_{\rm heat}$ raises the
post-merger entropy and can reduce compression, pair creation, and
rapid local burning as the remnant expands. However, the additional
heat can also drive coherent radial motion before thermal relaxation.

Overall, our results suggest that the retained collision energy
primarily determines whether a remnant survives its initial
dynamical and thermal adjustment, whereas the long-term mass of
surviving, hydrogen-rich remnants is largely determined by the
balance between disk accretion and stellar winds.
}

\begin{acknowledgments}
This material is based upon work supported by Tamkeen under the NYUAD Research Institute grant CG014. We thank D.N.C. Lin for insightful discussions that helped motivate this work. 
\end{acknowledgments}

\software{MESA \citep{PaxtonEtAl2011,PaxtonEtAl2013,PaxtonEtAl2015,
PaxtonEtAl2018,PaxtonEtAl2019,JermynEtAl2023}.}

\bibliographystyle{aasjournalv7.1}
\bibliography{agn_merger_apjl}

\end{document}